\documentclass{aa}  

\usepackage{graphicx}
\usepackage{caption}
\usepackage{subcaption}
\usepackage{amssymb,amsmath}
\usepackage{color}
\usepackage{epstopdf}
\usepackage{natbib}
\usepackage{multirow}
\usepackage[colorlinks=true, linkcolor=blue, citecolor=blue, filecolor=blue, urlcolor=blue]{hyperref}
\usepackage{placeins}
\usepackage{txfonts}
\usepackage{soul}
\usepackage{ulem}
\usepackage{orcidlink}

\definecolor{darkolivegreen}{rgb}{0.33, 0.42, 0.18}
\definecolor{atomictangerine}{rgb}{1.0, 0.6, 0.4}
\definecolor{auburn}{rgb}{0.43, 0.21, 0.1}
\definecolor{mint}{rgb}{0.24, 0.71, 0.54}
\definecolor{goldenrod}{rgb}{0.9, 0.45, 0.05}

\title{Anisotropy of dark matter profiles as a function of galaxy surface brightness: predictions from hydrodynamical simulations}

\titlerunning{Anisotropy of dark matter profiles}

\author{Silvio Rodriguez\inst{1}\thanks{silvio.rodriguez@unc.edu.ar}\orcidlink{0000-0001-5329-5242},
Yamila Yaryura\inst{1,2}\orcidlink{0000-0002-5545-1322},
Jose A. Benavides\inst{3,4}\orcidlink{0000-0003-1896-0424},
Laura D. Baravalle\inst{1}\orcidlink{0000-0001-6163-8807},
Laura Ceccarelli\inst{1,2}\orcidlink{0000-0002-2136-2591},
Diego Garcia Lambas\inst{1,2}\orcidlink{0000-0002-2929-4685}}
\authorrunning{S. Rodr\'iguez et al.}
\institute{
Instituto de Astronom\'ia Te\'orica y Experimental, UNC-CONICET, C\'ordoba, X5000BGR, Argentina
\and
Observatorio Astron\'omico de C\'ordoba, Universidad Nacional de C\'ordoba, X5000BGR, Argentina
\and
Department of Physics and Astronomy, University of California, Riverside, CA, 92521, USA
\and
Departamento de Astronomía, Universidad de La Serena, Av. Raúl Bitrán 1305, La Serena, Chile
}

\date{Accepted --. Received --; in original form --}

\abstract{We use IllustrisTNG and EAGLE simulations to derive the predictions of the projected mass distribution of galaxy haloes oriented 
with respect to the galaxy plane of rotation, which can be directly tested in lensing observations. We find that haloes and galaxy rotation planes, and projected halo mass distributions are mutually oriented.
We find that the deviations in the dark matter density ($\delta$) with respect to the plane of the disc of the central galaxy could be characterised by a relation of the form $\delta = \varepsilon \cos(2 \theta)$ (where $\theta$ indicates the departure of a given dark matter fraction from the disc plane, and $\varepsilon$ is a fit parameter).
By analysing the relation with surface brightness ($\mu$), we notice a strong dependence of $\varepsilon$ on $\mu$, in which the alignment is weak for high surface brightness galaxies and strong for low surface brightness galaxies.
These results are consistent for two different simulations with different feedback models.
Our findings indicate that samples of low surface brightness galaxies may be key to study the halo mass distributions and provide useful hints on the halo-galaxy connection and the capacity of simulations to predict the observations.
Upcoming large galaxy surveys may provide outstanding weak-lensing data to explore these simulation predictions and help our current understanding of galaxy evolution and/or the dark matter content and nature.
}


\begin{document}

\maketitle

\section{Introduction}
\label{sec_intro}


In the context of the $\Lambda$CDM cosmological model, galaxies form and evolve within dark matter haloes that assemble hierarchically through the accretion of matter and mergers with smaller systems \citep{White1991, Cole2000}. 
The distribution of dark matter within these haloes is one of the key predictions of the model \citep{Frenk1985, Hoffman1985, Frenk1988, Quinn1986, Hoffman1988, Efstathiou1988, Zurek1988}, as it reflects both the cosmological growth of structure and the physical processes involved in galaxy formation. 
Cosmological simulations show that dark matter haloes follow nearly universal density profiles \citep{Navarro1996, Navarro1997, Navarro2010} while exhibiting intrinsically triaxial shapes, whose properties are linked to their assembly history and to the anisotropic accretion of matter along the cosmic web \citep{Jing2002, Allgood2006, Bonamigo2015}.

Moreover, hydrodynamical cosmological simulations show that baryonic processes modify the internal structure of dark matter haloes, affecting not only their density profiles but also their shapes and orientations \citep{Schaye2015, Vogelsberger2014, Pillepich2018, tng2, Nelson2019}.  As a consequence, the relative orientation between galaxies and their host haloes provides important information on the relation between dark matter and baryonic physics, and constitutes a useful test of galaxy formation models.
In particular, the galaxy surface brightness may offer a window into this galaxy--halo connection. Since low surface brightness galaxies (LSBGs) are typically more dark matter dominated within their optical radii than their high surface brightness counterparts \citep{deBlok1997, deBlok2001, DiPaolo2019}, they are expected to retain a stronger imprint of the underlying halo structure \citep{Bothun1997, McGaugh1998}. Furthermore, LSBGs tend to form in haloes with high rotation, quantified by the $\lambda$ parameter \citep{Bullock2001}, which measures the fraction of the angular momentum of a halo with respect to the angular momentum that could be reached \citep{kulier2020, Perez-M2022, Perez-M2024}. 
For these reasons, a detailed analysis of the relation between the distribution and orientation of the dark matter component of the halo and the surface brightness of its central galaxy is relevant to deepen our understanding of galaxy evolution.

Gravitational lensing is a powerful tool to probe halo masses and shapes since the dark matter distribution cannot be directly observed. 
In particular, weak lensing allows for a statistical reconstruction of the projected mass distribution around galaxies through the coherent distortion of background sources \citep{Bartelmann2001, Hoekstra2013, Mandelbaum2018}. The next generation of wide-field imaging surveys, including the Legacy Survey of Space and Time \citep[LSST;][]{Ivezic2019} 
and the Euclid mission \citep{Laureijs2011, Euclid2025}, will increase the number of galaxies with high-quality weak lensing measurements, enabling unprecedented studies of the projected mass distribution around galaxies. 

In this work, we investigate the projected distribution of dark matter around central galaxies with different surface brightness using the IllustrisTNG \citep{Nelson2019} and EAGLE \citep{Crain2015, Schaye2015} cosmological hydrodynamical simulations.  We explore how the anisotropy of the projected halo mass relates to the orientation of the galaxy rotation plane. These predictions of our results could be tested with observations, fostering our understanding of the nature of the dark matter characteristics and the relation to the baryonic component.

This paper is organised as follows. We present the characteristics of both simulations and describe the galaxy samples in Sect.~\ref{sec:sample}. In Sect.~\ref{sec:DP} we present the results of our analysis of the dark matter distribution, characterising its anisotropy and its relation with the disc plane in Sect.~\ref{ssec:epsilon}, and we study in more detail how this anisotropy relates to the surface brightness in Sect.~\ref{ssec:mu}. Finally, we present our concluding remarks in Sect.~\ref{sec:conclusions}.

\begin{figure*}
    \centering
    \includegraphics[width=0.98\linewidth]{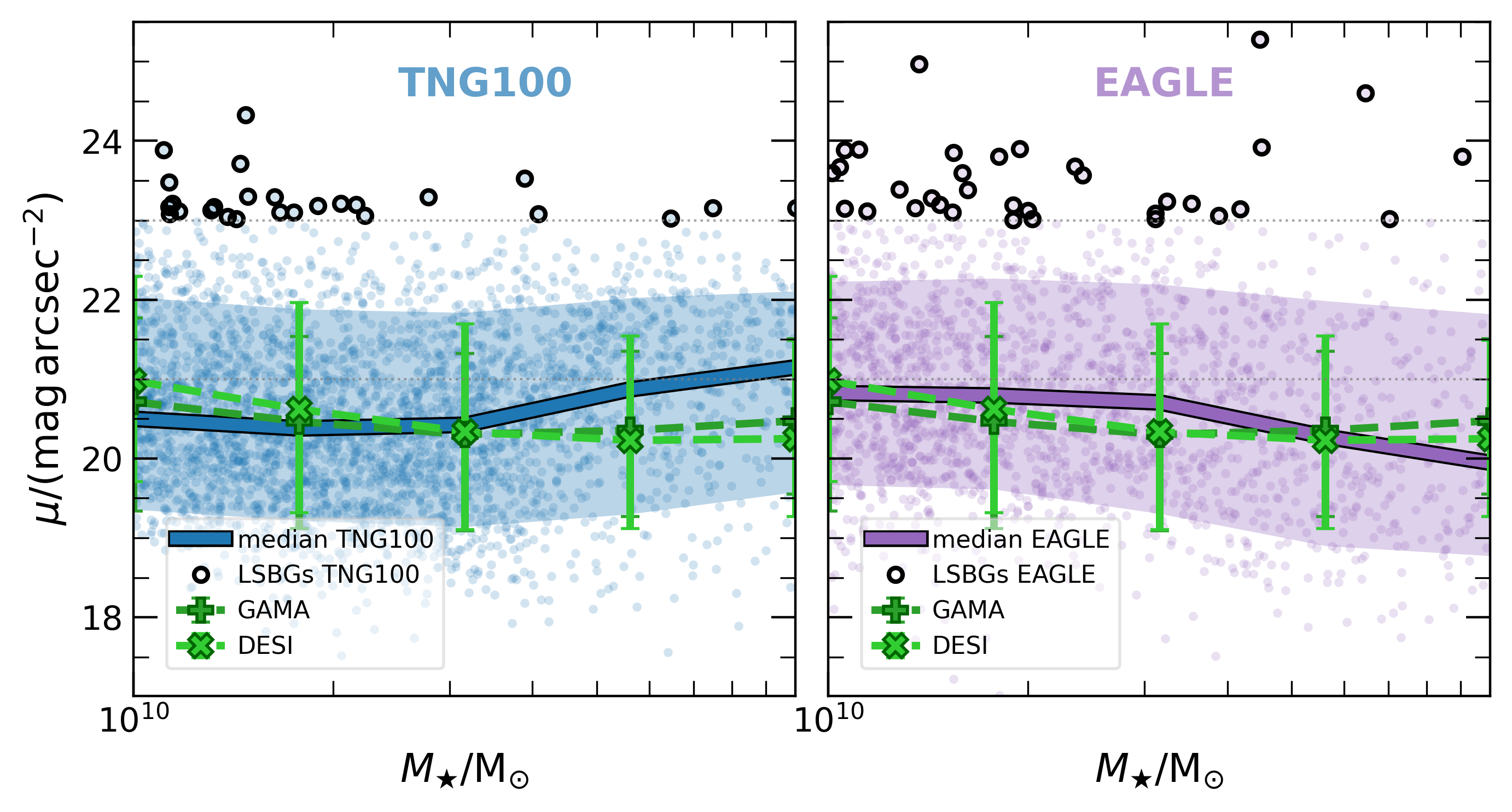}
    \caption{$\mu$ value as a function of $M_{\star}$ for both TNG100 (left panel) and EAGLE (right panel) simulations, for all the central galaxies in the $10^{10} \leq M_{\star}/\mbox{M}_{\sun} \leq 10^{11}$ mass range. Solid lines show the median $\mu$ values for TNG100 (blue) and EAGLE (purple) galaxies. The green dashed lines and their error bars show the median value and the area between the 10th and 90th percentiles for galaxies in DESI (green Xs) and GAMA (green crosses). The galaxies marked with a black border are the ones in the LSBGs sample for both simulations. The horizontal grey dotted lines show the lower and upper limits for the LSBGs and comparison samples, respectively.}
    \label{fig:mu_mass}
\end{figure*}
  
\section{Sample selection and comparison with observations}
\label{sec:sample}

\subsection{Cosmological simulations}
\label{sec:simus}

We use data from two different hydrodynamical cosmological simulation suites, IllustrisTNG\footnote{\href{}{https://www.tng-project.org/}} \citep{Nelson2019} and EAGLE\footnote{\href{}{https://eagle.strw.leidenuniv.nl/}} \citep{Crain2015, Schaye2015}. From IllustrisTNG we use TNG100-1 hydrodynamic box \citep{tng1, tng2, tng3, tng4, tng5}. The size of the box is 75 comoving $\mbox{Mpc}\,h^{-1}$, containing $1820^3$ dark matter particles, each one with a mass of 7.5$\times 10^6 ~ \mbox{M}_{\sun}$. In the case of the baryon component, the average mass of the gas particles is 1.4$ \times 10^6 ~ \mbox{M}_{\sun}$. The cosmological parameters of the simulation are the ones from Planck 2015 cosmology \citep{Planck2015}, i.e. $\Omega_m=0.3089$, $\Omega_{\Lambda}=0.6911$, and $h=0.6774$.

From EAGLE we use the hydrodynamical box L100N1504, with a comoving size of 67.77 $\mbox{Mpc}\,h^{-1}$, and $1504^3$ dark matter particles, each one with a mass of $9.7 \times 10^6 ~ \mbox{M}_{\sun}$. And with an initial baryonic mass given by $1.81 \times 10^6 ~ \mbox{M}_{\sun}$. The cosmology is consistent with a Planck 2013 \citep{Planck2013}, given by $\Omega_m=0.307$, $\Omega_{\Lambda}=0.693$, and $h=0.6777$. For both simulations, we consider the $z=0$ snapshot.

\subsection{DESI}
\label{sec:desi_dr1}

The Dark Energy Spectroscopic Instrument (DESI) survey is a five-year spectroscopic campaign designed to trace the large-scale structure and evolution of the Universe over a broad redshift interval, extending from $z=0$ to $z\lesssim 4$ \citep{DESI2026}. In this work, we make use of the publicly available DESI Data Release 1 (DR1)\footnote{\href{https://data.desi.lbl.gov/public/dr1/vac/dr1/stellar-mass-emline/}{https://data.desi.lbl.gov/public/dr1/vac/dr1/stellar-mass-emline/}}, which contains observations obtained during the first year of the main DESI survey. The release provides high-confidence spectroscopic redshifts for approximately 13.7 million objects classified as galaxies. DESI reaches surface brightness levels of roughly $\sim28.5$--$29~\rm{mag~arcsec^{-2}}$ in the $r$ band \citep{MartinezDelgado2023, Kwon2025}.


The stellar masses are obtained with Code Investigating GALaxy Emission (CIGALE; \citealt{Boquien2019, Yang2020}). The CIGALE analysis combines broad-band photometry in the $g$, $r$, $z$, $W1$, and $W2$ bands from the DESI Legacy Imaging Surveys \citep{desilegacy2019} with spectrophotometric information from ten synthetic bands, constructed by convolving the DESI spectra with the corresponding filter transmission curves.

To calculate the surface brightness of the observed galaxies from DESI, we use the $r$-band fluxes ($F_r$, measured in nanomaggies) and the half-light radii ($R_{\rm half}$, in arcsec)
. The apparent magnitude ($m_r$) can then be calculated from the flux as follows\footnote{Following the SDSS documentation \href{https://www.sdss4.org/dr12/algorithms/magnitudes/}{https://www.sdss4.org/dr12/algorithms/magnitudes/}}:

\begin{equation}
    m_r = 22.5 ~ \rm{mag} - 2.5 \log_{10}(F_r) \ ,
    \label{eq:mag_r}
\end{equation}

and the surface brightness is estimated as \citep{Graham2005}:

\begin{equation}
    \mu_r = m_r + 2.5 \log_{10}(2 \pi R_{\rm half}^2) \ .
    \label{eq:mu_r}
\end{equation}




\subsection{GAMA}
\label{sec:gama}

The Galaxy And Mass Assembly (GAMA\footnote{\href{https://www.gama-survey.org/}{https://www.gama-survey.org/}}) Survey \citep{Driver2009} is a multiwavelength observational program aimed at investigating galaxy formation and evolution in the nearby Universe. It comprises approximately 300,000 galaxies spanning the redshift interval $0\lesssim z \lesssim 0.25$, with spectroscopic observations conducted using the AAOmega instrument mounted on the Anglo-Australian Telescope (AAT). In this work, we rely on the third data release (DR3) of GAMA \citep{Baldry2018}, specifically using the StellarMassesv20 \citep{Taylor2011} and SersicCatSDSSv09 \citep{Kelvin2014} catalogues. The survey's deep imaging data reach r-band surface brightness limits of approximately $29~\rm{mag~arcsec^{-2}}$ \citep{Driver2011, Driver2016, Williams2016}.

For the surface brightness measurements of galaxies in the GAMA survey, we use column ``GALMUEAVG\_r'', which corresponds to the GALFIT effective surface brightness within the effective radius ($R_{\rm e}$) and is provided directly in the catalogues.

\subsection{Comparison between simulated and observed galaxies}
\label{sec:comparison}

Following \citet{Rodriguez2026}, we calculate the surface brightness $\mu$ and the ratio of the rotational kinetic energy to the total kinetic energy, $\kappa_{rot}$ \citep[which can be used as a proxy of the galaxy's morphology][]{Sales2010} for central galaxies in the stellar mass range given by $10^{10} \leq M_{\star}/\mbox{M}_{\sun} \leq 10^{11}$. We refer to this dataset as our base sample (with 3110 galaxies in TNG100 and 1771 in EAGLE). From this sample, we select all the galaxies with $\mu>23\,\mbox{mag~arcsec}^{-2}$ as our LSBGs sample (26 in TNG100 and 34 in EAGLE). For galaxies with $\mu<21\,\mbox{mag~arcsec}^{-2}$, we select those objects with similar mass and $\kappa_{rot}$ distributions than the LSBGs as our comparison sample (29 in TNG100 and 34 in EAGLE). For more details on the construction and characteristics of these samples, we refer to Figs.~2 and 3 from \citet{Rodriguez2026}.

For the host haloes of our samples of galaxies, we characterise the halo size by $r_{500}$, defined as the radius that encloses a sphere with a median density 500 times the critical density of the Universe. For halo mass, for our analysis we consider the total mass within $r_{500}$. ($M_{500}$) 


Figure~\ref{fig:mu_mass} shows the $\mu$ value as a function of $M_{\star}$ for both TNG100 (left panel) and EAGLE (right panel) simulations for galaxies in the base sample. 
To explore the behaviour of the simulated data, we compare the $\mu$-$M_{\star}$ relation in the simulations with a sample of galaxies from the DESI DR1 \citep{DESI2026} and GAMA. In both cases, the sample of observed galaxies is limited to $z < 0.1$. We show the $\mu$ median value (solid lines for simulations and green dashed lines for observations) and the 10th and 90th percentiles (shaded areas for simulations, error bars for observations) for observed and simulated galaxies. Although we do not classify the DESI and GAMA galaxies as central or satellites, the agreement between simulations and observations is remarkable.

For observations, the percentage of LSBGs in the stellar mass range $10^{10}-10^{11} \mbox{M}_{\sun}$ is $0.7\%$ for DESI and $0.9\%$ for GAMA, which suitably compare to simulations ($0.9\%$ TNG100 and $1.9\%$ EAGLE).

From now on, TNG100 will be our default simulation given that the results are similar and drive to the same conclusions. Unless specified, all figures and results are provided for TNG100 for simplicity. For completeness, we also show the equivalent figures for EAGLE in the appendix \ref{sec:EAGLE}.

\section{Anisotropic mass distribution}\label{sec:DP}

\subsection{Dark matter surface density profiles}

We characterise the distribution of the dark matter with respect to the disc of the central galaxy. For this aim, we rotate the dark matter particles to a coordinate system centred in the central galaxy, in which the $z$-axis is parallel to the angular momentum of the stellar component of the central galaxy, and therefore, the $x$ and $y$ axes lie in the plane perpendicular to the stellar spin component, thus coinciding with the disc plane. 
%
Then, we project all the particles onto the $x-z$ plane in order to simulate a galaxy and its halo projected in the sky in an edge-on configuration. We do the same procedure for both samples, LSBGs and comparison. It is important to notice that, for the halo, we use all the particles within $r_{500}$ regardless of whether these particles are identified by SUBFIND as linked to the central or a satellite.

\begin{figure*}
    \centering
    \includegraphics[width=\linewidth]{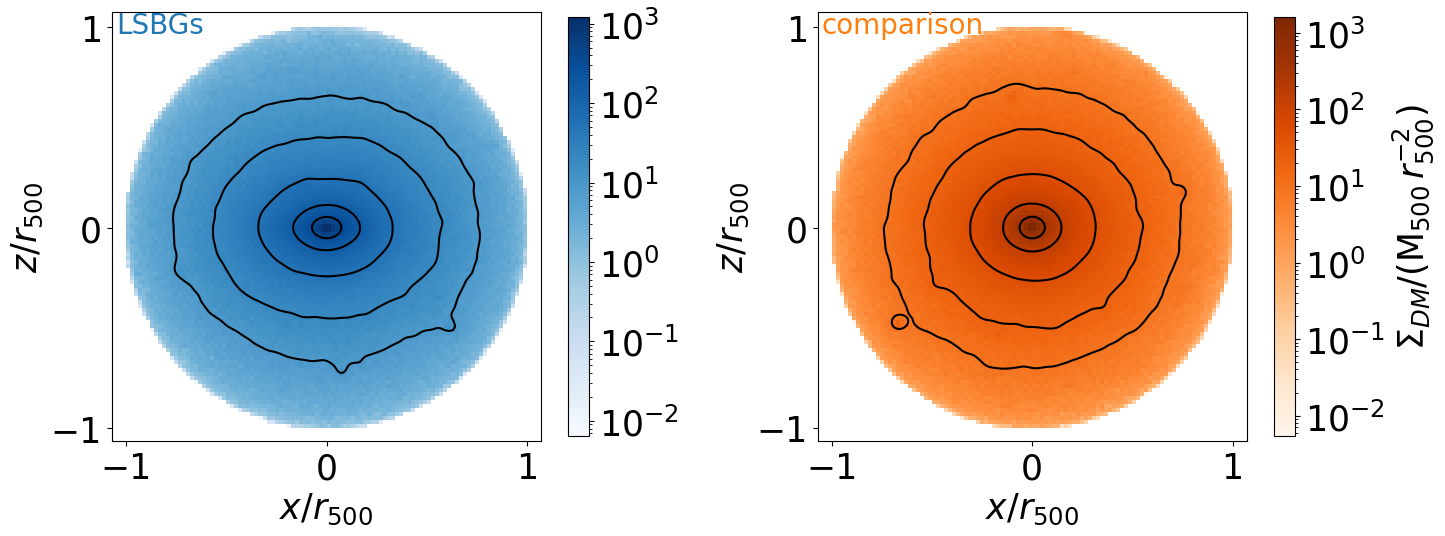}
    \includegraphics[width=\linewidth]{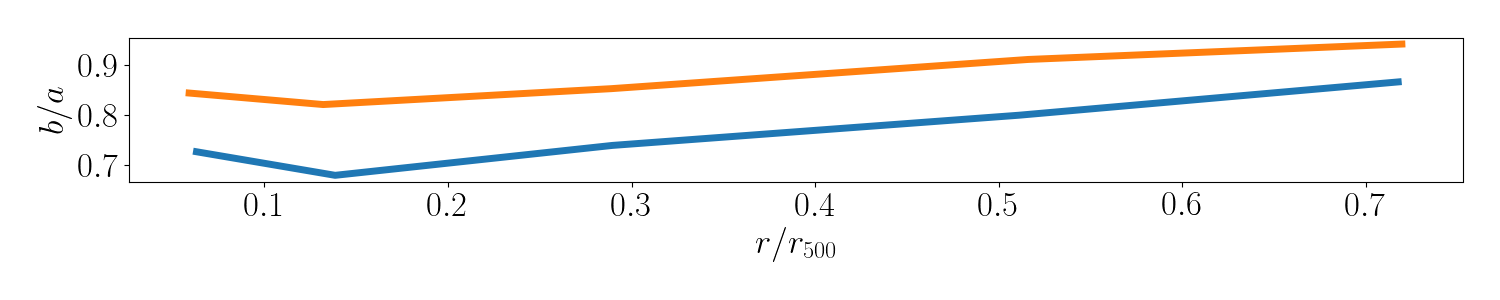}
    \caption{Dark matter density distribution ($\Sigma_{DM}$) projected in the $x-z$ plane, where the distances are normalised by $r_{500}$, for LSBGs (left panel, in shades of blue) and the comparison sample (right panel, in shades of orange), stacking all the dark matter particles for all galaxies in each sample, weighted by $1/M_{500}$ of their host halo. The black curves indicate the isocontours in $\Sigma_{DM}$, with levels corresponding to the densest 0.1, 0.25, 0.5, 0.75, and 0.9 fractions of the total dark matter mass, from the inner to the outer part of each plot.
    The lower panel shows the axial ratio ($b/a$) of an ellipse fitting of the mass surface density contours as a function of the distance to the centre.}
    \label{fig:histo}
\end{figure*}

In Fig.~\ref{fig:histo}, we present the dark matter surface density ($\Sigma_{DM}$, indicated by the colour gradient) projected in this $x-z$ plane, with the distances in units of $r_{500}$, for LSBGs (left panel) and the comparison sample (right panel), stacking all the dark matter particles for all galaxies in each sample, but weighting each particle by $1/M_{500}$ of its corresponding host halo. We notice that there is a slight anisotropy in the distribution, where the density profile tends to be flattened, with the major axis lying in the disc plane. Even though this behaviour is observed for both LSBGs and comparison samples, it is significantly more pronounced in the case of the LSBGs sample. The axial ratio (b/a) of an ellipse fitting of the mass surface density contours shown in the lower panel quantifies this difference.

\begin{figure}
    \centering
    \includegraphics[width=\linewidth]{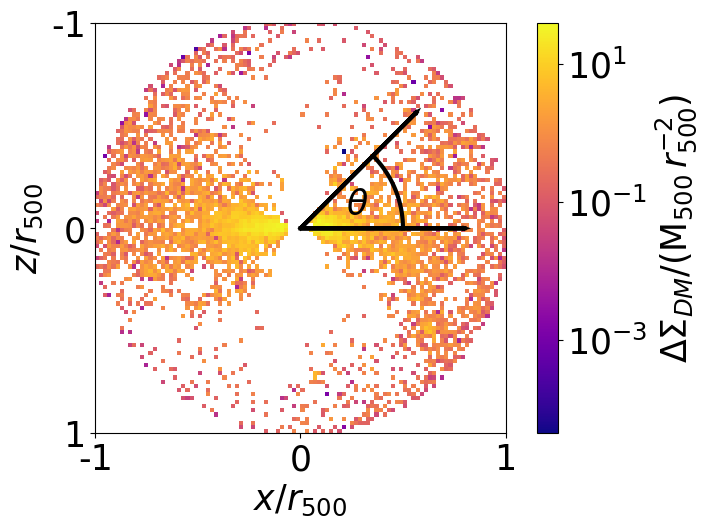}
    \caption{Difference in the dark matter surface density distribution ($\Delta \Sigma_{DM}$) between LSBGs and the comparison samples, removing values with $\Delta \Sigma_{DM}<0\,M_{500}\,r^{-2}_{500}$. Here we also indicate the angle $\theta$, which measures the departure from the disc plane.}
    \label{fig:stack}
\end{figure}

To highlight the difference in the anisotropy of the dark matter distribution between the samples, we measure the difference between the two density profiles shown in Fig.~\ref{fig:histo}. We show in Fig.~\ref{fig:stack} the normalized density difference between the LSBGs and the comparison sample ($\Delta \Sigma_{DM}$) (only $\Delta \Sigma_{DM}>0\,M_{500}\,r^{-2}_{500}$ are considered in order to remove the central overdensity). We can see that the dark matter around LSBGs tends to show a strong alignment with the central galaxy disc when we compare with the dark matter distribution of the comparison sample. This alignment is significantly stronger near the centre, but the effect extends up to $r_{500}$.

\subsection{Quantifying the anisotropy of the projected mass density distribution}
\label{ssec:epsilon}

In order to quantify the anisotropic density distribution with respect to the disc plane of central galaxies, we separate the $x-z$ plane into slices with equal area by separating the particles into different ranges of the angle with respect to the disc plane $\theta$ (shown in Fig.~\ref{fig:stack}). To assign particles to each slice, we fold the $x-z$ plane to the first quadrant (by using the absolute values of the positions in $x$ and $z$), so $\theta$ ranges from $0$ to $\pi/2$. Then we use a simple fit to the density in each slice given by:

\begin{equation}
    \Sigma(\theta) = \Sigma_{tot} (1+\varepsilon\cos(2\theta))
    \label{eq:sigma}
\end{equation}

where $\Sigma_{tot}$ is the average projected density in the whole halo, and $\varepsilon$ is a free parameter that characterises the departure from $\Sigma_{tot}$. Hence, $\varepsilon$ characterises the anisotropy of the mass distribution in the halo, showing the relative excess with respect to the mean mass density at a given projected angular distance from the disc plane.


\begin{figure*}
    \centering
    \includegraphics[width=\linewidth]{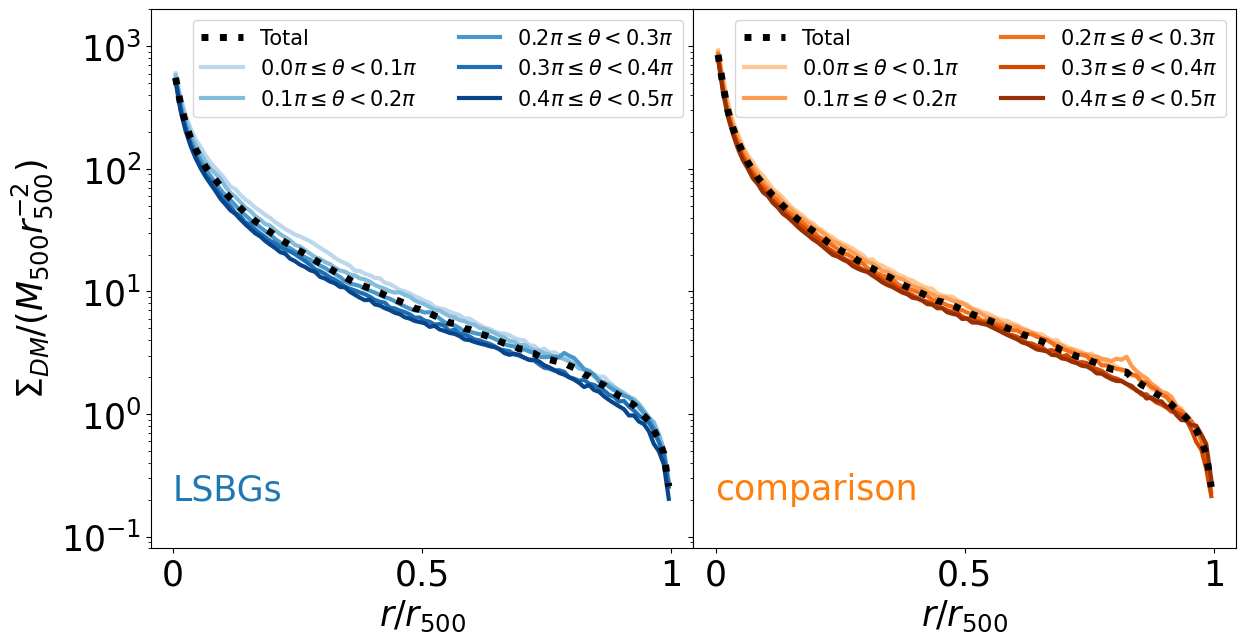}
    \caption{Weighted density profiles for equal angular slices as a function of the radial distances to the centre in units of $r_{500}$, for the LSBGs sample (left panel, in shades of blue) and the comparison sample (right panel, in shades of orange). The black dotted line indicates the $\Sigma_{tot}$ profile.}
    \label{fig:dens}
\end{figure*}

In Fig.~\ref{fig:dens} we show the density profiles for different slices as a function of the radial distance to the centre. We also show the total density profile $\Sigma_{tot}$ (black dotted lines). The left panel is for the LSBGs sample, and the right panel is for the comparison sample. We can see a clear departure from $\Sigma_{tot}$ depending on the value of $\theta$. The slices with low $\theta$ values systematically have a $\Sigma$ profile larger than $\Sigma_{tot}$, while those with a higher $\theta$ values show lower amplitude profiles. We observe this behaviour for both samples. However, the amplitude of this variation is larger for the LSBGs sample.

\begin{figure}
    \centering
    \includegraphics[width=\linewidth]{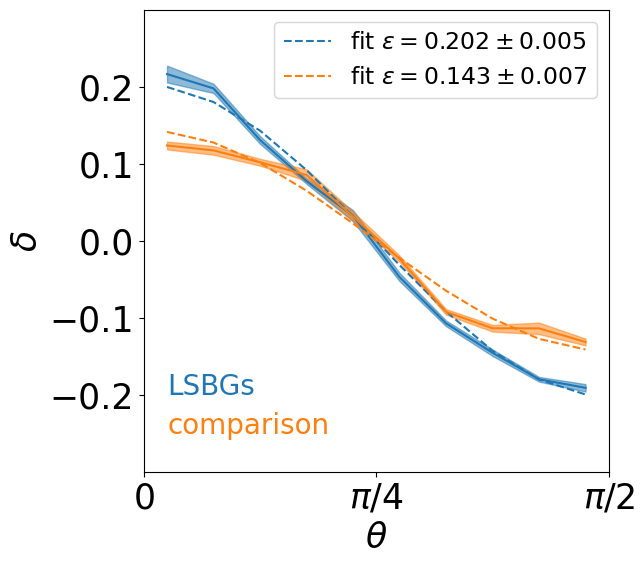}
    \caption{The proportional departures from $\Sigma_{tot}$ for each slice ($\delta$) as a function of $\theta$ for the LSBGs (blue) and comparison (orange) samples, in solid lines. The dashed lines show the best fit using eq.~\ref{eq:sigma}.}
    \label{fig:eps}
\end{figure}

In Fig.~\ref{fig:eps} we show the departures from $\Sigma_{tot}$ observed in Fig.~\ref{fig:dens}, parametrised by $\delta$ as a function of $\theta$ (solid lines). The value of $\delta$ is the best fit that satisfies $\delta=(\Sigma-\Sigma_{tot})/\Sigma_{tot}$ for each slice. We also show the fit to this relation using eq.~\ref{eq:sigma} (dashed lines). We notice that the amplitude of this relation is higher for LSBGs, with $\varepsilon=0.202 \pm 0.005$; meanwhile, $\varepsilon=0.143\pm0.007$ corresponds to the comparison sample. This figure quantifies the apparent difference between the dark matter distributions for both samples (LSBGs and comparison) observed in Fig.~\ref{fig:histo}, revealing that this apparent difference actually exists and is measurable.

\subsection{The $\mu$ dependence and comparison with EAGLE}
\label{ssec:mu}

In this section, we compute the dependence of the parameter $\varepsilon$ of the projected mass distribution as a function of the galaxy surface brightness $\mu$. For this analysis, we use the base sample, dividing it into two stellar mass bins with an equal number of galaxies, with the threshold value between them given by the median stellar mass ($\tilde{M}_{\star}$, which is $2.3 \times 10^{10} \mbox{M}_{\sun}$ for TNG100, and $2.1 \times 10^{10} \mbox{M}_{\sun}$ for EAGLE).

\begin{figure*}
    \centering
    \includegraphics[width=\linewidth]{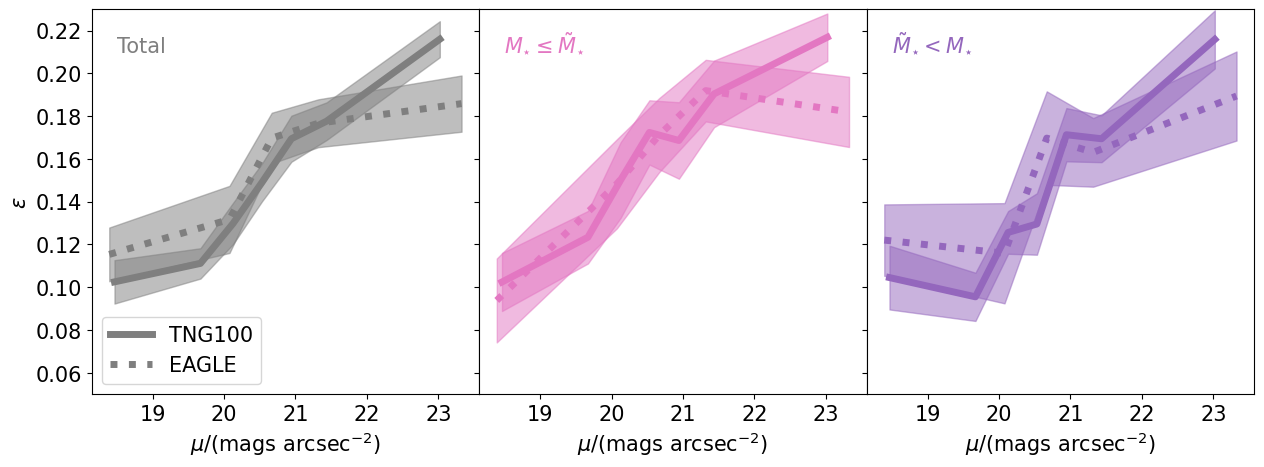}
    \caption{Median value of $\varepsilon$ as a function of $\mu$ for both simulations for the total sample (left panel), the low-mass bin (middle panel) and the high-mass bin (right panel). The solid line is for the TNG100 simulation while the dotted line is for EAGLE. The shaded areas indicate the median errors.}
    \label{fig:epsilon}
\end{figure*}

Figure~\ref{fig:epsilon} presents the median value of $\varepsilon$ as a function of $\mu$ for the two simulations, TNG100 (solid lines) and EAGLE (dotted lines). In this case, the value of $\varepsilon$ is calculated following the same procedure as in the previous section, but considering the dark matter particles of every single halo hosting a galaxy in our sample, instead of a stack of the haloes. For both simulations, we show the total sample (left panel), the low-mass bin (middle panel) and the high-mass bin (right panel). As can be seen in the figure, the median $\epsilon$ parameter scales mostly linearly with $\mu$. We notice that both simulations show the same behaviour. It is worth highlighting that the mass of the central galaxy does not play a role in this $\varepsilon$-$\mu$ relation.
Thus, we predict that galaxy lensing profiles from samples of galaxies will be significantly more anisotropic with respect to the galaxy planes when low surface brightness galaxies are considered. 







\section{Conclusions}
\label{sec:conclusions}

We use cosmological hydrodynamical simulations to analyse the dark matter distribution in haloes hosting central galaxies with different surface brightness. We focus on the anisotropy in the dark matter distribution and its relation to the orientation of the central galaxy disc. In particular, we study the anisotropy and the surface brightness dependence on the central galaxy deriving predictions for ongoing and future surveys.

Our study of the projected mass halo distribution around galaxies in the TNG100 simulation 
shows that galaxy surface brightness is an important parameter when analysing the anisotropy of the density distribution maps in stacked galaxy samples.
There is a remarkable dependence of the anisotropic distribution as a function of galaxy surface brightness. 
We notice that this result could depend on several astrophysical mechanisms as well as the nature of the dark matter. Our results rely on the $\Lambda$CDM predictions, where the implementation of star formation and feedback in the IllustrisTNG simulations provides successful fits to several statistical observational properties of galaxies. Of particular relevance for our work, the galaxy surface brightness as a function of the stellar mass content shown in Fig.~\ref{fig:mu_mass}.
Thus, we argue that this suitable agreement between the simulations and observations indicates that galaxy surface brightness as produced in the IllustrisTNG simulations provides confidence that the astrophysical evolution parameter settings are correctly implemented. So, we claim that the resulting decreasing projected mass density anisotropy as a function of galaxy mean surface brightness is not likely to be strongly dependent on the particular star formation recipes and feedback modelling adopted in the simulations. 
To reinforce this claim, we repeat the analysis with a different simulation (in this case EAGLE) which uses a different feedback model, finding analogous results.

Our analysis stresses the importance of low surface brightness galaxies in studies connecting halo and galaxy, particularly in the relation between the dark matter distribution and the angular momentum of the stellar component of the central galaxy. The strong alignment found in our study between galaxy rotation planes and halo mass distribution for LSBGs confirms the potential of focusing on these galaxy types. We also suggest that as the large-scale tidal field of the general mass distribution induces halo flattening and coherent orientation, LSBGs are ideal candidates to analyse the connection of the large-scale structure to halo spins and orientations. Our results show that the relics of this process can be better traced in samples of LSBGs.

The anisotropic mass density distribution for LSBGs that we predict using simulations can be studied through weak lensing analysis in ongoing surveys such as those provided by Euclid \citep{Laureijs2011, Euclid2025} and the LSST \citep{Ivezic2019}.
We argue that our simulation-based quantitative analysis predictions and future observational confrontation are of great interest given the potential implications for the nature of dark matter.

\begin{acknowledgements}
\end{acknowledgements}

\bibliographystyle{aa}
\bibliography{biblio.bib} 

\clearpage

\onecolumn

\appendix
\section{EAGLE}
\label{sec:EAGLE}







\begin{figure*}[!h]
    \centering
    \includegraphics[width=\linewidth]{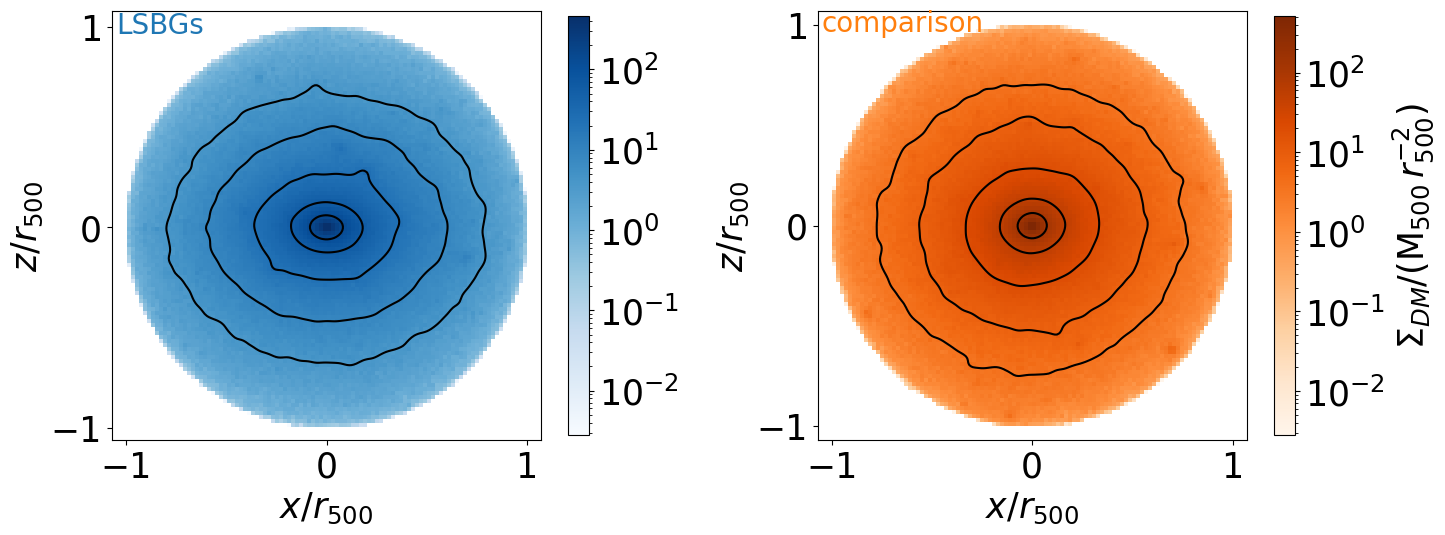}
    \includegraphics[width=\linewidth]{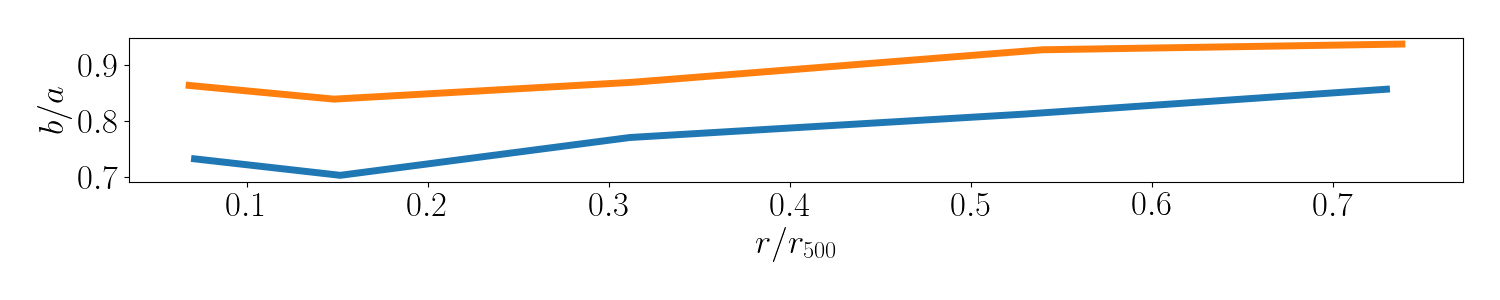}
    \caption{$\Sigma_{DM}$ projected in the $x-z$ plane as in Fig.~\ref{fig:histo} but for haloes in the EAGLE simulation.}
    \label{fig:eagle_histo_dirty}
\end{figure*}

\begin{figure}[!h]
    \centering
    \includegraphics[width=0.5\linewidth]{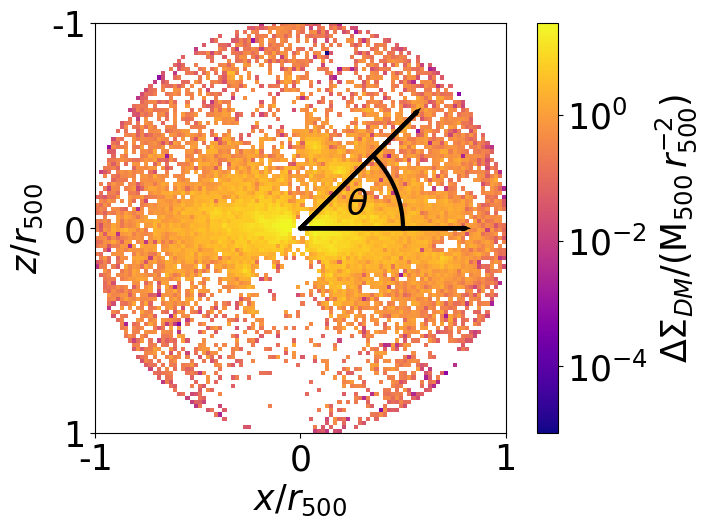}
    \caption{Difference in $\Delta \Sigma_{DM}$ between LSBGs and the comparison samples as in Fig.~\ref{fig:stack} but for haloes in the EAGLE simulation.}
    \label{fig:eagle_stack_dirty}
\end{figure}

\begin{figure*}[!h]
    \centering
    \includegraphics[width=\linewidth]{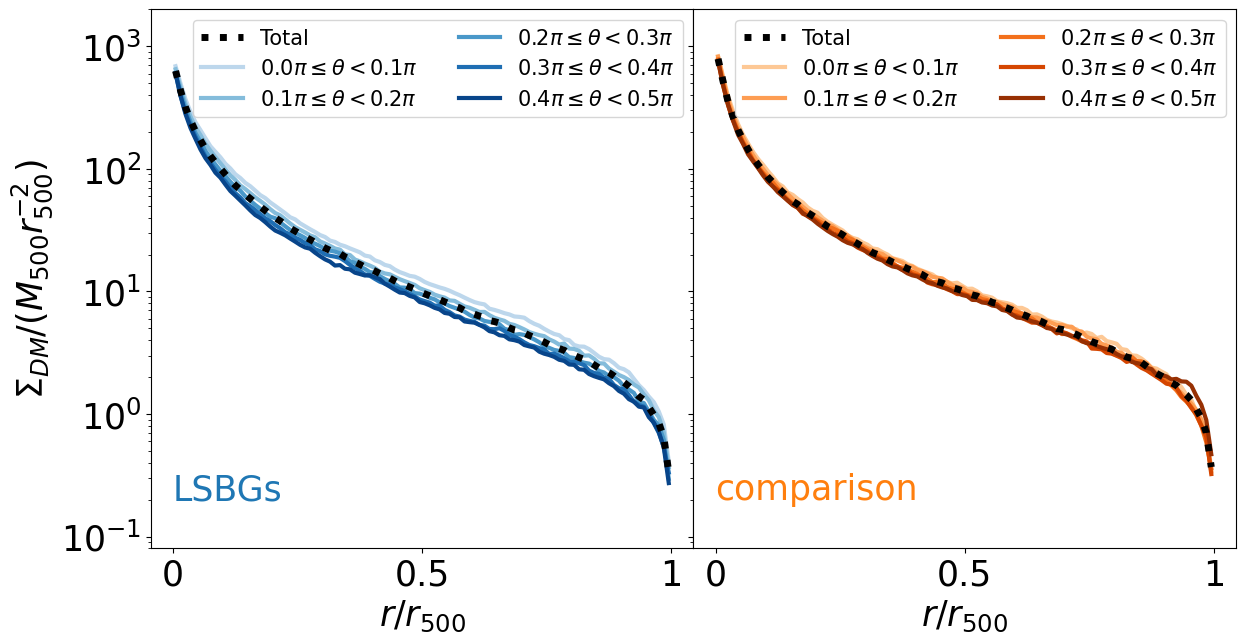}
    \caption{Weighted density profiles for equal angular slices as a function of the radial distances to the centre in units of $r_{500}$, as in Fig.~\ref{fig:dens}, but for haloes in the EAGLE simulation.}
    \label{fig:eagle_dens_dirty}
\end{figure*}

\begin{figure}[!h]
    \centering
    \includegraphics[width=0.5\linewidth]{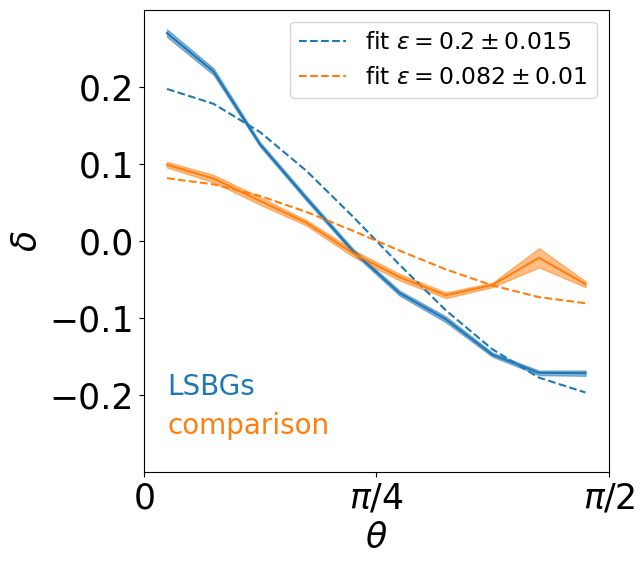}
    \caption{$\delta$ of each slice as a function of $\theta$ and the fit using eq.~\ref{eq:sigma} as in Fig.~\ref{fig:eps}, but for EAGLE.}
    \label{fig:eagle_eps_dirty}
\end{figure}

\end{document}